\documentclass[aps,prl,reprint,superscriptaddress,footinbib,amsmath,amssymb,floatfix,nolongbibliography]{revtex4-2}
\usepackage{graphicx}
\usepackage[hidelinks]{hyperref}

\newcommand{\rate}{\mathcal L}

\begin{document}
\title{Tidal Excitation of Gravity Modes in Binary Neutron Star Inspirals\texorpdfstring{\\}{ }with High-Accuracy Numerical Relativity}
\author{Elias R. Most}
\email{emost@caltech.edu}
\affiliation{TAPIR, Mailcode 350-17, California Institute of Technology, Pasadena, CA 91125, USA}
\affiliation{Walter Burke Institute for Theoretical Physics, California Institute of
Technology, Pasadena, CA 91125, USA}
\begin{abstract}
We present the first simulations in full numerical relativity to resolve
a tidal resonance of a core buoyancy ($g$) mode during binary neutron
star inspiral. This is enabled by well-balanced canonical hydrodynamics based on the Carter--Lichnerowicz equation leading to thermodynamically consistent inspirals. The mode amplitude present in our simulation is consistent with the core $g_1$ mode and exhibits
sixth-order convergence in good agreement with linear theory.
\end{abstract}
\maketitle

\textit{Introduction.}---During inspiral the tidal forcing sweeps through the
oscillation frequencies of each star. A displaced fluid element retains its
composition until weak reactions restore equilibrium. In a stratified core
its density contrast with its surroundings provides the restoring force for
gravity ($g$) modes~\cite{1992ApJ...395..240R}. At resonance the tide transfers
orbital energy into the mode~\cite{1994ApJ...426..688R,Lai:1993di}.
This transfer advances the inspiral and shifts the gravitational-wave phase after resonance~\cite{1994ApJ...426..688R,Lai:1993di,Revilla-Pena:2025ztm}.
For linear core $g$ modes in nonrotating stars, predicted phase shifts of
$10^{-3}$--$10^{-2}$ rad are difficult to resolve in a single event with current
detectors~\cite{Yu:2016ltf,Yu:2017cxe}. Third-generation detectors could probe
the stronger composition modes in nearby events or by combining signals from
many binaries~\cite{Yu:2017cxe,Ho:2023shr}.

Core $g$ modes couple weakly to the linear tide~\cite{Lai:1993di,Yu:2017cxe}.
At finite amplitude the mode frequency can track the rising tidal frequency, potentially
prolonging the energy transfer~\cite{Kwon:2024zyg,Kwon:2025zbc}. Coupling to
other modes can limit the amplitude~\cite{Reboul-Salze:2025gyi}. Numerical relativity simulations
have resolved tidal excitation of the fundamental ($f$) mode in eccentric
encounters~\cite{Gold:2011df} and followed its resonance through nonlinear
saturation in rapidly spinning binaries~\cite{Kuan:2024jnw}. An $f$-mode
resonance can even induce orbital eccentricity~\cite{Markin:2026sdm}.
Newtonian simulations find a nonlinear decrease in the $f$-mode frequency
late in the inspiral~\cite{Guo:2026jix}.

Core $g$ modes are important because they probe composition and weak reactions. A gradient in the
hyperon fraction supports a distinct family of $g$ modes in superfluid matter~\cite{Dommes:2015wul,Yu:2017cxe}.
Weak reactions involving hyperons can dissipate tidal motion and heat the core during
inspiral~\cite{Ghosh:2023vrx,Kantor:2026dpj}. For a strangeness-dependent chiral
mean-field (CMF) equation of state (EOS)~\cite{Dexheimer:2008ax,Cruz-Camacho:2024odu}, strangeness and electron equilibration
can become coupled far from chemical equilibrium~\cite{Storbacka:2026ehf}.
Testing how nonlinear tides affect the orbit and gravitational-wave phase thus
requires simulations that faithfully resolve the compression driving these reactions.

Numerical dissipation can accelerate the inspiral and mimic stronger
tides~\cite{Bernuzzi:2011aq,Dietrich:2017feu}. Higher-order hydrodynamics improves
phase convergence~\cite{Radice:2013hxh,Bernuzzi:2016pie}, with sub-radian phase
errors in selected high-resolution simulations~\cite{Kiuchi:2017pte,Kiuchi:2019kzt}.
Resolving core $g$ modes also requires accurate pressure support within each star.
Incomplete cancellation of pressure and gravity can heat the stellar surface,
altering the equilibrium profile and its inferred tidal deformability and mode
spectrum~\cite{Gittins:2024jui}. Such heating can also accelerate
Urca reactions and thereby alter the bulk viscosity of the
fluid~\cite{Alford:2019qtm,Camelio:2022ljs,Most:2022yhe}.
{In axisymmetric simulations, recovering the temperature from the
evolved entropy suppressed artificial heating~\cite{Chawhan:2025esv}.}

In Newtonian hydrodynamics, well-balanced schemes reconstruct local hydrostatic
equilibrium~\cite{2014JCoPh.259..199K,2016A&A...587A..94K}. The relativistic
schemes of Refs.~\cite{Gaburro:2021hof,Dumbser:2023see} require a prescribed
stationary solution, but in an inspiral each star moves across the grid
as the tide evolves.
Here we use the canonical momentum to discretize the pressure and gravitational
forces together and follow the resonant excitation of a core $g$ mode, in a
similar spirit to simulations of relativistic superfluids~\cite{Feng:2026ejk}. See also Ref.~\cite{Westernacher-Schneider:2019uyx}.

\textit{Well-balanced evolution.}---Binary initial data solve the Einstein constraints
and relativistic fluid equilibrium for a circular orbit~\cite{Baumgarte:1997xi,Gourgoulhon:2000nn,Tichy:2011gw}.
Write $q_\mu=hu_\mu$ for the canonical momentum and $h=1+e+p/\rho$ for the
specific enthalpy, with internal energy per unit mass $e$, pressure $p$ and rest-mass
density $\rho$ in units $G=c=1$. For irrotational flow $q_\mu$ is a potential
gradient. Helical symmetry along $k=\partial_t+\xi^i\partial_i$ then gives a
first integral in each star~\cite{Teukolsky:1998sh,Gourgoulhon:2000nn},
\begin{equation}
 C=-k^\mu q_\mu=\Pi-\xi^iq_i,\qquad \Pi=-q_t .
 \label{eq:first}
\end{equation}
At rest with zero shift this reduces to $\Pi=\alpha h=\mathrm{const}$, where
$\alpha$ is the lapse. The orbital term permits a physical gradient of $\Pi$ in the
binary, and radiation reaction drives the subsequent inspiral.

In a well-balanced scheme, pressure and gravity cancel for a discrete
equilibrium~\cite{2014JCoPh.259..199K}. The Carter--Lichnerowicz
form of the Euler equation makes this balance explicit~\cite{Gourgoulhon:2006bn,Markakis:2016udr},
\begin{equation}
 \partial_t q_i=-\partial_i\Pi
 -V^j(\partial_jq_i-\partial_iq_j)
 +\frac{\alpha}{W}\left(\partial_i h-\frac{\partial_i p}{\rho}\right),
 \label{eq:crocco}
\end{equation}
where $V^i=u^i/u^t$ is the transport velocity and $W=\alpha u^t$ is the Lorentz factor. The geometry enters through the
canonical variables and their coefficients, without explicit metric derivatives. The thermodynamic force
vanishes on a cold equilibrium profile with $dp=\rho\,dh$. In a static star
the Bernoulli gradient and vorticity also vanish.

\begin{figure}[!t]
\centering
\includegraphics[width=\columnwidth]{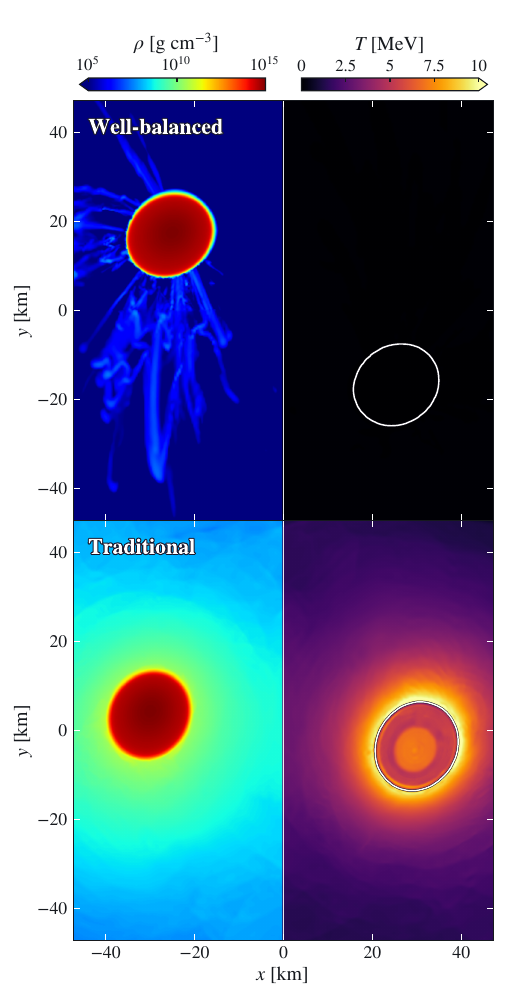}
\caption{\label{fig:inspiral}Equatorial rest-mass density, $\rho$, (left) and
temperature, $T$, (right) after $71$ ms of inspiral for our highest-resolution case.
The white contour marks $\rho=10^{12}\,{\rm g\,cm^{-3}}$.
Inside this contour the median equatorial temperature is $0.01$ MeV
in the well-balanced evolution (top). Instead, a hot artificial envelope surrounds each
star in the traditional evolution (bottom).}
\end{figure}

\begin{figure}[t]
\centering
\includegraphics[width=\columnwidth]{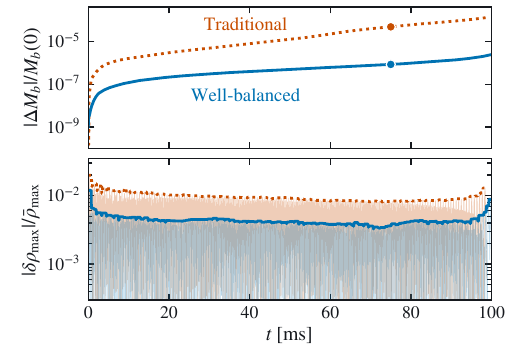}
\caption{\label{fig:history}Baryon mass, $M_b$, within a radius of $118$~km (top) and maximum
rest-mass density, $\rho_{\max}$, (bottom) for the runs in Fig.~\ref{fig:inspiral}.
We plot absolute fractional deviations from the initial mass and from
the time-averaged maximum density of each run. Circles mark the mass
comparison at $75$ ms. Thick curves in the lower panel give the running
maximum over $1$ ms.}
\end{figure}

We evolve the Valencia momentum density~\cite{1997ApJ...476..221B} $S_i=Dq_i$ and the entropy
density $Ds_{\rm adv}$, where $D=\sqrt{\gamma}\rho W$ is the densitized
baryon density. The baryon flux carries the entropy per baryon $s_{\rm adv}$
and electron fraction $Y_e$. At each vertex we use these quantities
and the density to recover the temperature and enthalpy.
This fixes $\Pi=-hu_t$. In the smooth stellar interior we
reconstruct $(\Pi,q_i,s,Y_e)$ on both sides of each face, with $s$ the
EOS entropy per baryon.

The common face metric gives $h^2=-g^{\mu\nu}q_\mu q_\nu$ on each
side. We invert the EOS for density and temperature at this $h$, $s$
and $Y_e$. At rest with zero shift and constant $\Pi$, both sides recover
$h=\Pi/\alpha$. Equal entropy and composition then give equal pressures.

We evaluate the force in Eq.~\eqref{eq:crocco} on a sixth-order centered
stencil. At rest with zero shift and constant $\Pi$, this force vanishes
if $\Delta p=\rho_{LR}\Delta h$ on every link, where $\rho_{LR}$ is
the link density. A sampled equilibrium can leave a residual
(Appendix~\ref{app:balance}). Combining the force
with baryon transport gives the Carter momentum flux and its geometric
source (Appendix~\ref{app:stage}).

The Harten--Lax--van Leer (HLL) solver~\cite{Einfeldt:1988} supplies
the fluxes in a local orthonormal frame~\cite{Pons:1998ae}. In the smooth interior we replace
the central momentum flux by the Carter flux and retain HLL dissipation.
Near shocks and in the atmosphere we reconstruct primitive variables.
On each refinement level of the numerical grid, internal mass and momentum fluxes cancel
between adjacent vertices. Rest-mass and energy density evolution use the limited fluxes
directly. Recovering the temperature from advected entropy can then
change the energy density.
We use fifth-order targeted reconstruction (TENO5)~\cite{2016JCoPh.305..333F}
and the fourth-order ECHO flux correction~\cite{DelZanna:2007pk}.

\begin{figure*}[t]
\centering
\includegraphics[width=\textwidth]{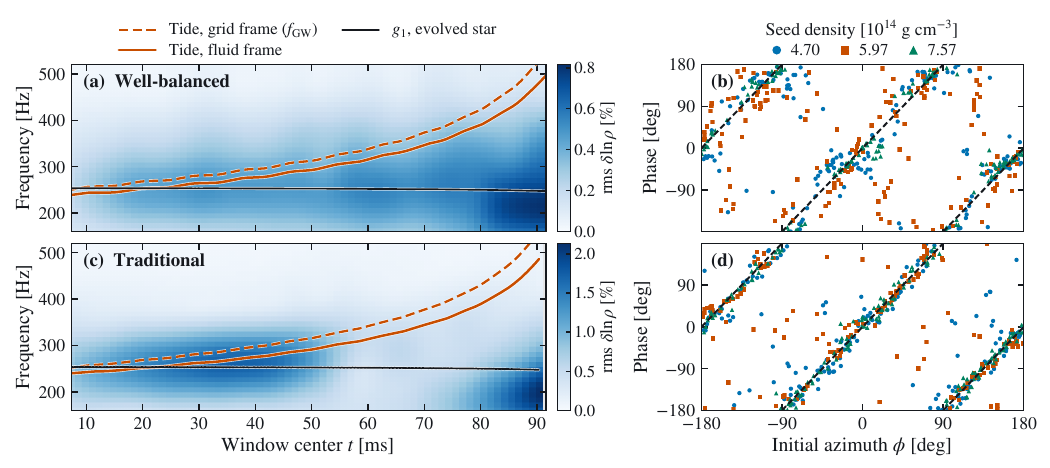}
\caption{\label{fig:gmode_spectrum}Lagrangian density oscillations in
the high-resolution inspirals. In (a) the well-balanced star continues to
oscillate near the $g_1$ frequency as the tide sweeps past it.
Panels (a,c) give the rms spectral amplitude of $\ln\rho$ along
600 tracers in $14.8$ ms windows.
The color scales differ between rows. Gray indicates times beyond
the last window. Orange curves give the quadrupolar forcing on the grid
and in the frame turning with the fluid. The black curve in each panel
gives the redshifted $g_1$ frequency of the evolved star in simulation
time. Panels (b,d) show the phase over
$39.4$--$73.9$ ms versus initial azimuth $\phi$ after subtracting a common
phase at each seed density. We show tracers with amplitudes above half
their group median. Black dashed lines trace $2\phi$ modulo $2\pi$.}
\end{figure*}

\textit{Setup.}---We use a GPU port of the Frankfurt/IllinoisGRMHD (FIL)
code~\cite{Most:2019kfe} built on {the AMReX~\cite{2019JOSS....4.1370Z}
infrastructure used previously in Refs.~\cite{Most:2020ami,Most:2022ojl,Most:2026uga,Feng:2026ejk}}. We evolve the spacetime with the Z4c
formulation~\cite{Bernuzzi:2009ex,Hilditch:2012fp}.
The eccentricity-reduced irrotational initial binary is computed using FUKA~\cite{Papenfort:2021hod} for two unmagnetized stars of nominal
isolated mass $1.95\,M_\odot$ at a separation of $89$~km. The well-balanced (WB)
and traditional evolutions use the thermodynamically corrected {CMF EOS}
(Appendix~\ref{app:tablerepair}) on domains of half-width $3024$~km.
The finest grid spacings for the low, med and high resolutions in
the figures are $0.338$, $0.257$ and $0.211$~km, respectively.

\textit{Results.}---Artificial heating changes the buoyancy of a displaced
fluid element and hence the star's $g$-mode spectrum.
Ref.~\cite{Gittins:2024jui} found that the
temperature profile from a post-processed merger simulation shifted the $g_1$ frequency from $278$ to $622$ Hz. Such a star would encounter resonance much later in the inspiral.

At core densities the EOS correction imposes $dp=\rho\,dh$ along the cold
equilibrium sequence, where composition varies with density. A displaced fluid element
retains its entropy and composition in smooth flow since we neglect weak
reactions, including Urca processes~\cite{Arras:2018fxj}. At the ambient
pressure its density then differs from that of its surroundings,
providing the buoyancy that supports composition modes.

Figure~\ref{fig:inspiral} shows how cold the WB stars remain. After
$71$ ms the median equatorial temperature inside the
$10^{12}\,{\rm g\,cm^{-3}}$ contour is $0.01$ MeV at the minimum value of our tabulated EOS.
In the traditional run, energy-based
temperature recovery on the same EOS gives an initial central temperature
of about $6$ MeV. The outer layers heat from below $0.1$ MeV to
$5$--$8$ MeV. The hot envelope associated with artificial surface
heating~\cite{Gieg:2025ivb,Doulis:2026avr,Most:2019kfe} is absent
in the WB run.

By $75$ ms the baryon mass within a radius of $118$~km has fallen by
$4.8\times10^{-5}$ of its initial value in the traditional run
[Fig.~\ref{fig:history}]. With WB it has increased by only
$8.5\times10^{-7}$, a factor of $57\times$ smaller in magnitude.
Within $0.5$ ms of this time, the maximum density deviates from its
mean by up to $0.36\%$ with WB and $0.82\%$ in the traditional run.
At fixed grid spacing ($0.211$~km), WB thus better preserves stellar
quasiequilibrium, allowing us to resolve the core $g$ mode.

\textit{Tidal excitation of the core $g$ mode.}---In the adiabatic,
frozen-composition limit the equilibrium tide displaces isobars without
compressing the fluid. To isolate the dynamical tide we measure the
oscillatory part of $\ln(\rho/\rho_0)$ along $5\times10^4$ tracers per
star, where $\rho_0$ is each tracer's initial density.

We compute the linear modes of a nonrotating star with the EOS and
baryon mass of the evolved star. We solve the relativistic polar
perturbation equations in the low-frequency form of
Refs.~\cite{Detweiler:1985zz,Kruger:2014pva} with an outgoing
Zerilli wave~\cite{Zerilli:1970se}. The quadrupolar core $g_1$ frequency
is $262.07$ Hz, redshifted to $251$--$253$ Hz over $39.4$--$73.9$ ms,
within the spectral width of the measured line.

In the high-resolution WB run the quadrupolar tide in the frame
turning with the fluid has swept past the redshifted $g_1$ frequency
by $24.6$ ms [Fig.~\ref{fig:gmode_spectrum}(a)]. Over
$39.4$--$73.9$ ms the forcing frequency in this frame
rises from $277$ to $359$ Hz in simulation time, while the spectral
peaks on all three density shells lie at $248$--$249$ Hz. The phase
winds twice around the star, as expected for the $m=2$ tide
[Fig.~\ref{fig:gmode_spectrum}(b)].

We find no secular decay of the WB oscillation. From $34.6$ to $61.9$ ms
the peak compression in the $230$--$280$ Hz band increases from
$0.48\%$ to $0.55\%$. The traditional simulation also has a clear $m=2$
pattern, but its peak drifts upward with the tide and weakens from
$1.73\%$ to $0.47\%$ [Fig.~\ref{fig:gmode_spectrum}(c,d)].
Artificial damping at the stellar surface~\cite{Cerda-Duran:2009xon}
may contribute to this decline. The frequency drift also carries power
out of the band.

\begin{figure}[t]
\centering
\includegraphics[width=\columnwidth]{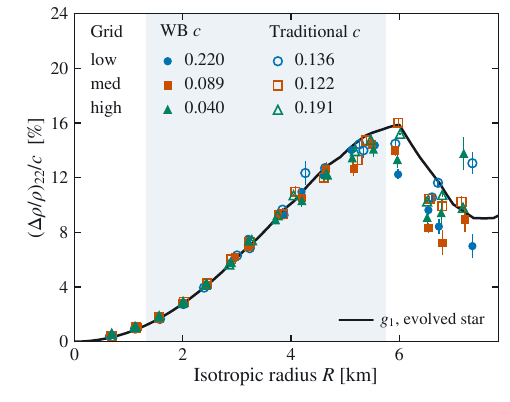}
\caption{\label{fig:gmode_radial}Equatorial quadrupolar compression
divided by the amplitude $c$ fitted over
$1.33\,\mathrm{km}<R<5.76\,\mathrm{km}$ (shaded). Here, $\rho$ is the rest-mass density.
The initial density profile sets the isotropic radius $R$.
We filter $\ln\rho$ along tracers at $264$ Hz in $12.3$ ms
windows centered at $38.2$ ms ($73.9$ ms for low-resolution well-balanced (WB) evolution).
The solid black curve shows the linear $g_1$ eigenfunction consistent with the evolved star normalized to unit fluid
inertia. Filled symbols correspond to WB, unfilled to traditional simulations. Different colors denote resolutions.}
\end{figure}

For frozen entropy and electron fraction the linear eigenfunction predicts
$\Delta\rho/\rho=\Delta p/(\Gamma_1 p)$, where
$\Gamma_1=(\partial\ln p/\partial\ln\rho)_{s,Y_e}$. Projecting onto
$\sin^2\theta\,e^{2i\phi}$ and fitting one amplitude $c$ per profile
reveals the radial structure of the mode [Fig.~\ref{fig:gmode_radial}].
The compression rises approximately as $R^2$ near the center and turns
over near $R=5.9$~km. All six profiles agree with the linear eigenfunction
to about $5\%$ in the fitted core. Together the
frequency, angular phase and radial structure identify the oscillation
as the tidally excited linear core $g_1$ mode.

\begin{figure}[t]
\centering
\includegraphics[width=\columnwidth]{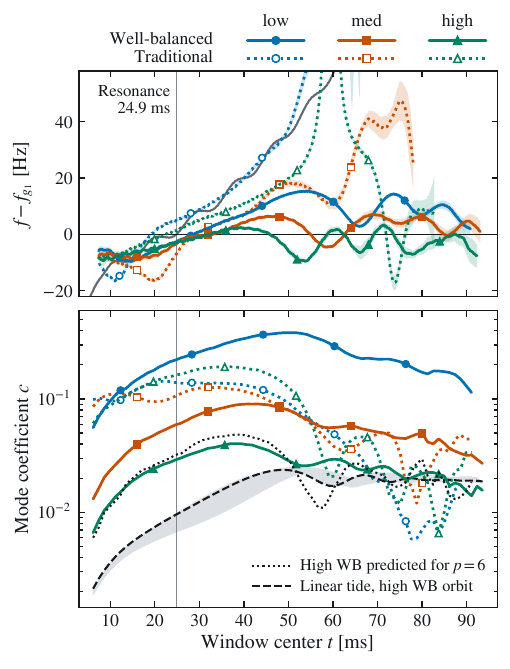}
\caption{\label{fig:gmode_convergence}Quadrupolar response at three
resolutions. The upper panel shows the frequency
offset from the core $g_1$ mode $f_{g_1}=262.07$ Hz in stellar proper time, measured in
$14.8$ ms windows. Shading gives tracer sampling errors. The vertical line marks the resonance (see also Fig.~\ref{fig:gmode_spectrum}), and the gray line the forcing frequency. The lower panel shows the $g_1$ mode amplitude $c$ fitted in
$12.3$ ms windows. Assuming sixth-order convergence, the two coarser simulations predict the high-resolution WB amplitude (black dotted curve), in good agreement with the high-resolution simulation.
The dashed curve gives the linear tide along the high-resolution WB
orbit.}
\end{figure}

\textit{Convergence of the tidal response.}---The WB oscillation frequency
approaches the linear eigenfrequency as the binary inspirals
[Fig.~\ref{fig:gmode_convergence}, top]. We can see that for the WB evolutions this is the case in all runs, whereas the traditional runs are nonconvergent and even exhibit frequency drifts in the low-resolution simulations.
The radial and tangential contributions to the tidal overlap nearly
cancel, making the amplitude sensitive to small errors in the fluid motion
even when the mode shape is well resolved. At $38.2$ ms, after resonance
[Fig.~\ref{fig:gmode_convergence}, bottom], the traditional runs give
$c=0.136$, $0.122$ and $0.191$ from coarse to fine. The WB amplitudes
decrease systematically from $0.329$ to $0.0885$ to $0.0402$.
Fitting $c=c_\infty+A(\Delta x)^p$ gives a mean order $p=6.02$, consistent with sixth-order convergence.

To predict the amplitude independently, we extract the tidal coupling
from the residue of the $g_1$ pole in the relativistic response of the
reference star~\cite{HegadeKR:2024agt,Gao:2026sbm}. We integrate the
forced oscillator along the measured orbits in the local fluid frame
and apply the same filter to the predicted and simulated compressions
(see also Refs.~\cite{Barker:1975ae,Hinderer:2007mb,Pitre:2023xsr,HegadeKR:2025qwj,Taylor:2008xy,2016JCoPh.305..333F,DelZanna:2007pk}).
At $38.2$ ms, sixth-order extrapolation of the two finest WB grids
gives $c_\infty=0.0188$, within the range $0.0174$--$0.0191$ predicted
by linear theory [Fig.~\ref{fig:gmode_convergence}, bottom].

\textit{Conclusions and outlook.}---Resolving a tidal resonance of a
composition mode requires preserving the cold stratification of a star
as it moves across the grid. By pairing the momentum flux with the
geometric source and recovering temperature from advected entropy using canonical hydrodynamics,
we have followed a cold neutron star binary through resonance.
The companion excites the linear core $g_1$ mode, which persists
as the tidal frequency increases.
Fully calibrating the well-balanced scheme requires thermodynamically
consistent initial data, with the same EOS and baryon mass in the
equilibrium, evolution and mode calculations. The initial fluid motion
also matters. Even before the stars reach our initial separation of
$89$~km, the mode responds to off-resonant tidal forcing~\cite{Lai:1993di}. This may in part explain why our simulations do not exhibit nonlinear resonance locking~\cite{Kwon:2024zyg,Kwon:2025zbc}.
Quasiequilibrium data omit part of the resulting displacement and
velocity, which affect the phase and amplitude at resonance.
{Carter-type equations have recently been solved for relativistic superfluids, where Ref.~\cite{Feng:2026ejk} evolves
canonical momentum by constrained transport~\cite{Evans:1988qd,Etienne:2010ui}. It will be interesting if such a scheme can be generalized to the well-balanced hydrodynamics case.}
Finally, our longest WB runs span $100$ ms at computationally affordable resolutions,
opening the way to systematically study how weak reactions driven by the compression
feed back on the tide~\cite{Storbacka:2026ehf,Kantor:2026dpj}.

\begin{acknowledgments}
The author gratefully acknowledges insightful discussions with A. Hegade, J. Kwon, S. Teukolsky, T. Venumadhav, F. Foucart, M. Storbacka, and N. Yunes. ERM acknowledges support from the U.S. National Science Foundation {(NSF)} under Grant No. PHY-2541792. ERM is also supported by a Research Fellowship from the Sloan Foundation and a William H. Hurt Scholarship at Caltech.
This work used the NSF-supported Horizon supercomputer at the Texas
Advanced Computing Center (TACC) at The University of Texas at Austin
under allocation AST26007.
The author acknowledges the use of Delta at the National Center for Supercomputing Applications (NCSA) through allocation PHY210074 from the Advanced Cyberinfrastructure Coordination Ecosystem: Services \& Support (ACCESS) program, which is supported by National Science Foundation grants \#2138259, \#2138286, \#2138307, \#2137603, and \#2138296. We acknowledge support from OpenAI's Researcher Access Program for providing access to ChatGPT models to support this work. Work in this paper used OpenAI's ChatGPT 6.1-sol and 6.2-astra, and Anthropic's Opus 5.5, as well as Fable 5, 5.1 and 5.2. These large language models (LLMs) were used in editing the manuscript and in deriving the optimal stencils and dissipation for the well-balanced scheme in a series of extended trials.
\end{acknowledgments}

\appendix
\section{Thermodynamic force}
\label{app:balance}
In the Carter--Lichnerowicz equation~\eqref{eq:crocco}, the
thermodynamic force on the specific momentum $q_i$ is
\begin{equation}
 (\partial_t q_i)_{\rm th}
 =\frac{\alpha}{W}\left(\partial_i h-\frac{1}{\rho}\partial_i p\right).
 \label{eq:thermoforce}
\end{equation}
This force vanishes for $dp=\rho\,dh$. Entropy and composition
gradients can contribute to the Valencia momentum equation through
\begin{equation}
 D(\partial_t q_i)_{\rm th}
 =\alpha\sqrt{\gamma}\,(\rho\,\partial_i h-\partial_i p).
 \label{eq:thermodensity}
\end{equation}

On a link from $L$ to $R$ along $x^i$ let $\Delta X=X_R-X_L$
and denote the arithmetic mean by a bar. With link density $\rho_{LR}$
the force before division by the grid spacing is
\begin{align}
 \Delta h_{\rm th}&=\Delta h-\frac{\Delta p}{\rho_{LR}},\nonumber\\
 f_{\rm th}(L,R)&=\bar\alpha\,\overline{\sqrt{\gamma}}\,
                         \rho_{LR}\Delta h_{\rm th}.
 \label{eq:thermolink}
\end{align}
We choose $\rho_{LR}$ so that the coefficient of $-\Delta\alpha$
in $-D_{LR}\Delta\Pi+\Delta(\alpha\sqrt{\gamma}\,p)$ equals the
mean densitized Eulerian energy. With $\Pi=\alpha hW-\beta^a q_a$
and $E=\rho hW^2-p$, splitting the flux as $\sqrt{\gamma}(\alpha p)$ gives
\begin{equation}
 D_{LR}\,\overline{hW}-\overline{\sqrt{\gamma}}\,\bar p
       =\overline{\sqrt{\gamma}\,E}.
 \label{eq:lapsecoefficient}
\end{equation}
With link Lorentz factor $\overline{hW}/\bar h$, the $\Delta h$
terms in $-D_{LR}\Delta\Pi+f_{\rm th}$ cancel. Thus
\begin{align}
 D_{LR}&=\overline{\sqrt{\gamma}}\,\rho_{LR}\frac{\overline{hW}}{\bar h},
                  \nonumber\\
 \rho_{LR}&=\frac{\bar h}{(\overline{hW})^2}
       \left(\frac{\overline{\sqrt{\gamma}\,E}}{\overline{\sqrt{\gamma}}}
                       +\bar p\right).
 \label{eq:endcoeff}
\end{align}
A nonpositive or nonfinite $\rho_{LR}$ is replaced by $\bar\rho$.
This fallback need not satisfy Eq.~\eqref{eq:lapsecoefficient}.
With the weights of Eq.~\eqref{eq:linkweights}, the force density at vertex $j$ is
\begin{equation}
 D_j(\partial_t q_i)_{j,\rm th}
 =\sum_{m=1}^3 w_m\frac{f_{\rm th}(j,j+m)+f_{\rm th}(j-m,j)}{\Delta x^i}.
 \label{eq:thermostencil}
\end{equation}
Reversing a link along $x^i$ reverses the force.

At rest with zero shift and constant $\Pi$, only $f_{\rm th}$
remains. Consider a cold isentrope with
$p=\kappa\rho^2$, $h=1+2\kappa\rho$ and constant $\sqrt{\gamma}$.
Then $\Delta p=\bar\rho\,\Delta h$, and Eq.~\eqref{eq:endcoeff} gives
\begin{align}
 \rho_{LR}&=\overline{\rho h}/\bar h,\nonumber\\
 \Delta h_{\rm th}&=\frac{\Delta\rho\,(\Delta h)^2}{4\bar h\,\rho_{LR}} .
 \label{eq:coldlink}
\end{align}
The link residual is cubic in the density jump.
For a smooth equilibrium on a uniform grid, let
$f(r)=f_{\rm th}(x,x+r)$. Only odd powers of $r=m\Delta x$
survive in $f(r)-f(-r)$ in Eq.~\eqref{eq:thermostencil}.
Since $dp=\rho\,dh$ gives $f'(0)=0$ and
$\sum_m w_m m^3=\sum_m w_m m^5=0$, the centered force density
is $\mathcal O(\Delta x^6)$.

\section{Well-balanced scheme}
\label{app:stage}
At face $f=j+1/2$ in direction $d$, the well-balanced
momentum flux is
\begin{equation}
 {F_{S_i}^{\rm WB}=F_{S_i}^{\rm Carter}+\Delta F_{S_i}^{\rm HLL}.}
 \label{eq:endwbflux}
\end{equation}
The Carter flux supplies central advection and pressure. The HLL
correction supplies dissipation and limiter terms.

\textit{Carter--Lichnerowicz flux.}---On a link $(\ell,r)$ we
use $D_{\ell r}$ from Eq.~\eqref{eq:endcoeff} and $q^d=\gamma^{da}q_a$
at each vertex. The fluxes are
\begin{align}
 F^d_{D,\ell r}
   &=D_{\ell r}\left(\bar\alpha\,\frac{\overline{q^d}}{\overline{hW}}
                                   -\bar\beta^d\right),\nonumber\\
 F^d_{S_i,\ell r}
   &=\bar q_i F^d_{D,\ell r}+\delta_i^d\overline{\alpha\sqrt{\gamma}\,p}.
\end{align}
The sixth-order stencil sums all links crossing $f$,
\begin{align}
 (B_6 X)_f&=2\sum_{m=1}^{3}w_m\sum_{k=0}^{m-1}X_{j-k,j-k+m},\nonumber\\
 (w_1,w_2,w_3)&=(3/4,-3/20,1/60).
 \label{eq:linkweights}
\end{align}
With $F^{J,d}=B_6 F^d$ and $\rate$ the negative discrete divergence,
the two-point discretization $G_i$ of Eq.~\eqref{eq:crocco} satisfies
\[
 D G_i+q_i\rate F_D^J=\rate F_{S_i}^J+\mathcal S_i^{\rm link},
\]
where $\mathcal S_i^{\rm link}$ is the link metric work. The difference
in central baryon fluxes carries the mean specific momentum,
\begin{align}
 \bar q_{i,f}&=(q_{i,j}+q_{i,j+1})/2,\nonumber\\
 F_{S_i}^{\rm Carter}&=(B_6 F^d_{S_i})_f
             +\bar q_{i,f}\big[F_D^{\rm cen}-(B_6 F^d_D)_f\big].
 \label{eq:endcarter}
\end{align}

\textit{HLL flux.}---At a common face metric, the solver uses the left
and right Valencia states and their physical fluxes along $d$,
\begin{align}
 \mathbf U&=(D,S_i,\tau),\nonumber\\
 F_D&=DV^d,\nonumber\\
 F_{S_i}&=S_i V^d+\delta_i^d\alpha\sqrt{\gamma}\,p,\nonumber\\
 F_\tau&=\tau V^d+\alpha\sqrt{\gamma}\,p\,v^d .
 \label{eq:endvalflux}
\end{align}
Here $\tau=\sqrt{\gamma}E-D$ and $v^d=(V^d+\beta^d)/\alpha$
is the Eulerian velocity. For acoustic speeds $\lambda_\pm^d$, we set
\begin{equation}
 \lambda_L=\min(\lambda^d_{-,L},\lambda^d_{-,R}),\quad
 \lambda_R=\max(\lambda^d_{+,L},\lambda^d_{+,R}).
\end{equation}
With $\Delta\mathbf U=\mathbf U_R-\mathbf U_L$, the HLL flux is
\begin{align}
 \mathbf F_*&=\frac{\lambda_R\mathbf F_L-\lambda_L\mathbf F_R
                       +\lambda_L\lambda_R\Delta\mathbf U}{\lambda_R-\lambda_L},
                       \nonumber\\
 \mathbf F^{\rm HLL}&=
 \begin{cases}
  \mathbf F_L,&\lambda_L\ge0,\\
  \mathbf F_*,&\lambda_L<0<\lambda_R,\\
  \mathbf F_R,&\lambda_L<0,\ \lambda_R\le0.
 \end{cases}
 \label{eq:endhll}
\end{align}
For $X=s_{\rm adv},Y_e$ the sign of $F_D^{\rm HLL}$ selects
the donor in $F_{DX}^{\rm HLL}=X_{\rm up}F_D^{\rm HLL}$.
The central flux uses the same physical fluxes and the
fourth-order ECHO stencil~\cite{DelZanna:2007pk},
\begin{align}
 (\mathcal E_4 X)_f&=(26X_f-X_{f-1}-X_{f+1})/24,\nonumber\\
 \mathbf F^{\rm cen}&=\mathcal E_4[(\mathbf F_L+\mathbf F_R)/2]_f .
 \label{eq:endcentral}
\end{align}
Using donor states (superscript $0$) for the unit-speed
local Lax--Friedrichs flux (LLF), we compute
\begin{align}
 \mathbf F^{\rm LLF}&=(\mathbf F_L^0+\mathbf F_R^0
                                -\mathbf U_R^0+\mathbf U_L^0)/2,\nonumber\\
 \mathbf F^{(1)}&=\mathbf F^{\rm LLF}+\theta_1
                        (\mathbf F^{\rm HLL}-\mathbf F^{\rm LLF}),\nonumber\\
 \mathbf F^{\rm HO}&=\mathbf F^{\rm tr}
                                      +\delta\mathbf F^{\rm ext},\nonumber\\
 \mathbf F^{\rm lim}&=\mathbf F^{\rm lo}+\theta_2
                        (\mathbf F^{\rm HO}-\mathbf F^{\rm lo}),\nonumber\\
 \Delta F_{S_i}^{\rm HLL}&=F^{\rm lim}_{S_i}-F^{\rm cen}_{S_i}.
 \label{eq:endhllremainder}
\end{align}
Before ECHO we take $\theta_1=1$ for a finite HLL flux.
Otherwise we use the LLF flux directly if finite.
For $(D,S_i,\tau)$, $\mathbf F^{\rm tr}=(\mathcal E_4\mathbf F^{(1)})_f$
and $\mathbf F^{\rm lo}=\mathbf F^{\rm LLF}$. If the entropy flux
check fails on a face with primitive reconstruction, both use the
full donor flux, or zero if it is unavailable.
The same $\theta_2$ limits all fluxes, including $F_{DX}$,
using the density and composition bounds at both vertices. Mass and energy
use the limited flux directly. With inactive limiters, no
entropy fallback and zero exterior increment,
\begin{equation}
 \Delta F_{S_i}^{\rm HLL}=
 \mathcal E_4[F_{S_i}^{\rm HLL}-(F_{S_i,L}+F_{S_i,R})/2]_f .
\end{equation}

\textit{Scheme selection and transition.}---A well-balanced vertex
requires a finite Carter force, clear shock flags and three admissible
seven-point axial stencils. On each stencil the density at every point
and each successive pressure triple must satisfy
\begin{align}
 \rho&>100\rho_{\rm atm},\nonumber\\
 \frac{|p_{k+1}-2p_k+p_{k-1}|}{p_{k+1}+2p_k+p_{k-1}}&\le0.05 ,
\end{align}
with a positive denominator. Let $N_{\rm WB}$ count the well-balanced
vertices adjacent to the face. Two such vertices and six active stencil
points permit reconstruction of $(\Pi,q_i,s,Y_e)$. Otherwise, or if
either EOS inversion fails, both HLL states use primitive reconstruction.
This fallback leaves $N_{\rm WB}$ unchanged.
The two normal pressure tractions are
\begin{align}
 \mathcal P^{\rm Carter}&=(B_6\overline{\alpha\sqrt{\gamma}\,p})_f,\nonumber\\
 \mathcal P^{\rm cen}&=\mathcal E_4[\alpha_f\sqrt{\gamma_f}(p_L+p_R)/2]_f .
\end{align}
Both adjacent vertices use the same momentum flux,
\begin{equation}
 F^d_{S_i,f}=
 \begin{cases}
 F_{S_i}^{\rm WB},&N_{\rm WB}=2,\\
 F^{\rm lim}_{S_i}+\delta_i^d(\mathcal P^{\rm Carter}-\mathcal P^{\rm cen}),
                                           &N_{\rm WB}=1,\\
 F^{\rm lim}_{S_i},&N_{\rm WB}=0 .
 \end{cases}
 \label{eq:endapplied}
\end{equation}
The exterior correction acts on eligible planar faces between
conventional vertices on a selected refinement level (level 5 in
the six-level tests). Let $\hat t$ follow the
sum of the six planar stencil baryon currents, counting inactive samples
as zero. Rotating $\hat t$ by $+\pi/2$ gives $\hat n$. With stage
coefficients $c_\parallel$ and $c_\perp$, the correction is
\begin{align}
 \epsilon_D&=F_D^{\rm tr}-(B_6\overline{DV^d})_f,\nonumber\\
 \delta F_{D,\max}&=\min\big(|\epsilon_D|,0.1\min(D_j,D_{j+1})\big),\nonumber\\
 \delta F_D^{\rm ext}&=-\delta F_{D,\max}\,\operatorname{clip}_{[-1,1]}
                    (c_\parallel\hat t^d+c_\perp\hat n^d),\nonumber\\
 \delta\mathbf F^{\rm ext}&=\delta F_D^{\rm ext}(\mathbf U/D)_{\rm donor}.
\end{align}
The sign of $\delta F_D^{\rm ext}$ selects the donor.
For both labels, $\delta F_{DX}^{\rm ext}=X_{\rm donor}
\delta F_D^{\rm ext}$.
Before primitive recovery, the Valencia momentum update at vertex $j$ is
\begin{equation}
 \dot S_{i,j}=-\sum_d\frac{F^d_{S_i,j+1/2}-F^d_{S_i,j-1/2}}
                              {\Delta x^d}+\mathcal S_{i,j}.
 \label{eq:endupdate}
\end{equation}
The geometric source $\mathcal S_{i,j}$ is the link metric work at
well-balanced vertices and the nodal Valencia source with its bounded
interface correction at conventional vertices.
On one grid level the interior fluxes cancel in the volume sum
of Eq.~\eqref{eq:endupdate}, including at mixed faces.

\section{Thermodynamic pressure correction}
\label{app:tablerepair}
Both schemes use a pressure correction that enforces
$dp=\rho\,dh$ along the cold, beta-equilibrated part of the EOS. Let $p_0(\rho)$ and $h_0(\rho)$ denote the original pressure and
enthalpy on this track. Integrating from the original pressure at
$\rho_a=1.07\times10^{12}\,{\rm g\,cm^{-3}}$ gives the correction
\begin{equation}
 \delta p(\rho)=\int_{\rho_a}^{\rho}\rho'\frac{dh_0}{d\rho'}\,d\rho'
                  -[p_0(\rho)-p_0(\rho_a)]
 \label{eq:coldrepair}
\end{equation}
for $\rho>\rho_a$, with $\delta p=0$ for $\rho\leq\rho_a$. At each
density knot we add $\delta p$ to the pressure and subtract
$\delta p/\rho$ from the specific internal energy at every tabulated
temperature and electron fraction. The two changes cancel in
$h=1+e+p/\rho$, preserving the tabulated enthalpy. The corrected
cold track satisfies $dp=\rho\,dh_0$ above $\rho_a$ to integration accuracy.
Perturbations use the derivatives of the repaired table.

\bibliography{references}
\end{document}